\documentclass[%
reprint,
superscriptaddress,
amsmath,amssymb,
aps,
prl
]{revtex4-2}

\usepackage[T1]{fontenc}
\usepackage[utf8]{inputenc}
\usepackage[english]{babel}
\usepackage{lmodern}
\usepackage{graphicx}
\usepackage{dcolumn}
\usepackage{bm,upgreek}
\usepackage{soul}
\usepackage[normalem]{ulem}
\usepackage{subcaption}
\usepackage[utf8]{inputenc}
\usepackage{color}
\usepackage{multirow}

\usepackage{physics}
\usepackage{hyperref}

\usepackage{bibunits}

\begin{document}

\newcommand{\papertitle}{First Demonstration of Isotope-Resolved Spectroscopy with the BICEPS Linear Paul Trap}
\title{ \papertitle}

\author{P. Lassègues}
\affiliation{LNCMI, Université de Toulouse, CNRS, 31400 Toulouse, France}
\affiliation{Department of Physics and Astronomy, Instituut voor Kern-en Stralingsfysica, KU Leuven, 3001, Leuven, Belgium}
\author{J.A.L. Grondin}
\affiliation{Department of Physics and Astronomy, Instituut voor Kern-en Stralingsfysica, KU Leuven, 3001, Leuven, Belgium}
\affiliation{Université Catholique de Louvain, Institute of Condensed Matter and Nanosciences, 1348 Louvain-la-Neuve, Belgium}
\author{N. Vlekken}
\affiliation{Department of Physics and Astronomy, Instituut voor Kern-en Stralingsfysica, KU Leuven, 3001, Leuven, Belgium}
\author{R. Van Duyse}
\affiliation{Department of Physics and Astronomy, Instituut voor Kern-en Stralingsfysica, KU Leuven, 3001, Leuven, Belgium}
\author{B. Hendrickx}
\affiliation{Department of Physics and Astronomy, Instituut voor Kern-en Stralingsfysica, KU Leuven, 3001, Leuven, Belgium}
\author{A. Dorne}
\affiliation{Department of Physics, University of Strathclyde,107 Rottenrow East
Glasgow , UK}
\author{S. Kraemer}
\affiliation{Department of Physics and Astronomy, Instituut voor Kern-en Stralingsfysica, KU Leuven, 3001, Leuven, Belgium}
\author{R.P. de Groote}
\affiliation{Department of Physics and Astronomy, Instituut voor Kern-en Stralingsfysica, KU Leuven, 3001, Leuven, Belgium}

\date{\today}

\begin{abstract}
We report on the design, construction, and commissioning of a linear Paul trap developed as a core component of the BICEPS experiment (Bespoke Ion Cooling Experiment for Precision Spectroscopy). Designed for future operation at a radioactive-ion-beam facility, the trap has been thoroughly tested and characterized using strontium atoms ionized by laser, confirming its readiness for beamline integration. We also report first demonstration measurements of isotope shifts in strontium ions for the $^2D_{3/2} \rightarrow ^2P_{1/2}$ Repumping transition and the $5s^2S_{1/2}\rightarrow 4d^2D_{5/2}$ Clock transition. This platform establishes the experimental foundation for a cooling and bunching scheme that will deliver cold ion bunches suitable for high-resolution spectroscopy of radionuclides. 
\end{abstract}

\maketitle

\section{Introduction}

Measurements of nuclear electromagnetic properties provide insight into the structure of atomic nuclei and serve as benchmarks for nuclear-structure models. Techniques such as collinear laser spectroscopy (CLS) \cite{kaufmann_laser_2019,bai_electromagnetic_2022,koszorus_proton-neutron_2021} and resonant ionization spectroscopy (RIS) \cite{procter_development_2012,cocolios_high-resolution_2016} have been widely used to probe ground and long-lived isomeric states. These methods benefit from high sensitivity and selectivity but are inherently limited by the short interaction times associated with fast ion beams, restricting the achievable resolution for narrow or weak transitions.

Trap-based spectroscopy offers an alternative approach by confining ions for extended periods, allowing laser and radiofrequency fields to interact with the sample under well-controlled conditions \cite{marmet_precision_1997,likforman_precision_2016}. In a trap, ions can be cooled to low kinetic energies, and their motion and environment can be precisely controlled, enabling measurements with uncertainties at the hertz level \cite{lewty_spectroscopy_2012,hanley_precision_2021}. This makes traps particularly suited for studying higher-order nuclear moments, which produce very small shifts in atomic energy levels.

In this work, we present the BICEPS trap, developed to perform high-precision spectroscopy on ions under controlled laboratory conditions. The trap is currently operated with stable ions to commission the system and validate the methods for loading, cooling, and interrogation. These experiments establish the performance of the trap and demonstrate its suitability for high-resolution measurements.

While the present study focuses on the stable-ion commissioning, the design of the BICEPS trap has been prepared for future adaptation to radioactive-ion experiments \cite{10.1063/5.0287178}. In such an implementation, ions from a beamline could be delivered into the trap following upstream preparation stages, allowing the same precision spectroscopy techniques to be applied to short-lived species.

The following sections describe the BICEPS trap, its current operation with stable ions, and the methods used to characterize its performance.

\section{Experimental setup}

\subsection{Vacuum system} The trap is housed in a standard  spherical octagon vacuum chamber as science chamber (Kimball physics MCF600-SphOct-F2C8). During operation, a Ultra High Vacuum (UHV) of $<1 \cdot 10^{-11}$ mbar  is reached through the use of a 75L/s ion getter pump (VacIon Plus 150 Starcell) and a titanium sublimation pump (TSP) (Gamma Vacuum G360819). The oven section is pumped by a 84L/s turbo-molecular pump (nEXT85d cf63 nw16 80w). Differential pumping between the oven section and the science chamber allows UHV conditions to be maintained in the trapping region despite the temporary pressure increase during loading. See figure \ref{fig:trapchamber}.

\subsection{Atomic beam} 
\begin{figure}[h]
	\centering
	\includegraphics[scale =0.4]{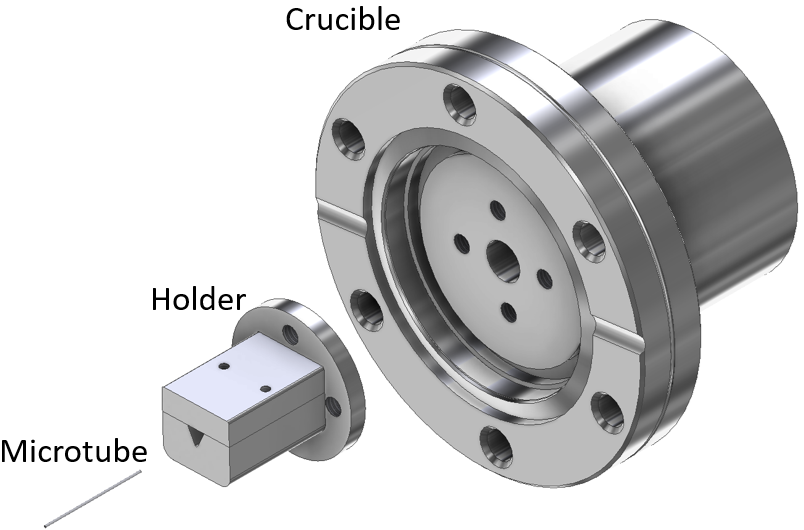}
	\caption{Computer-Aided Design (CAD) model of the atomic oven: an array of micro-tubes (only one represented) of 20 mm length and 413 $\mu m$ diameter are used to provide a collimated beam of atoms.}
	\label{fig:oven}
\end{figure}

To load the ion trap, we first produce a collimated beam of neutral strontium atoms, which will be ionized within the trap. To maximize the number of atoms reaching the trapping region while minimizing deposition on surrounding surfaces, and to ensure efficient and reproducible ion loading, we use an array of stainless steel microtubes to improve collimation of the atomic beam \cite{vishwakarma_simple_2019,letellier_loading_2023} (see Fig. ~\ref{fig:oven}). These tubes have a length of 20 mm and a diameter of 413$\mu$m (27 gauge), corresponding to an angular aperture of 20.65 mrad. This value characterizes the geometric angular scale of the microtubes and should not be interpreted as a direct measurement of the atomic-beam divergence. Previous studies of similar microtube arrays have shown that the angular distribution may exhibit broad wings even when its half-width at half-maximum remains relatively small \cite{letellier_loading_2023}. In the present work, we assume that additional broadening of the angular distribution is negligible under the operating conditions considered. Microtubes are stacked in a reversed  triangle shaped holder so that regular ordered stacking of tubes produces a hexagonal pattern. The holder can contain $\approx$ 100 microtubes.
This holder is fixed to a custom-made stainless steel crucible wrapped in a resistive heating filament that surrounds the crucible, allowing it to reach temperatures up to 600 °C.
During loading of the trap, the valve to the oven section is open and the vacuum in the science chamber spikes to $ \sim10^{-9}$, rapidly going down to operation value once closed.

In the molecular flow regime, neglecting the space between the micro-tubes, the number of particles leaving the oven per second is determined by the following formula \cite{chiggiato_vacuum_2014} :

\begin{equation}
\Phi = \frac{1}{4} N\, n \, \bar v \, A \, \tau
\end{equation}

where $N$ is the number of tubes, $n$ is the atomic density in the source region, $\bar v$ the mean thermal speed of the atoms, $A$ the exit area of the tube and $\tau$ the Clausing (transmission) factor.
For an operating temperature of 200$^\circ$C. The atom density in the crucible can be estimated from the total saturated vapor pressure (see \cite{alcock_vapour_1984})  
giving a flux of $\Phi \approx 1.64 \times 10^8~\mathrm{atoms/s}$. Accounting for the 1.5 mm diameter aperture of the trap (see next section) located approximately 50 cm from the oven, the atomic flux reaching the trap is estimated to be $\Phi_{\mathrm{trap}}\approx1.6\times10^{6}$ atoms/s. A detailed experimental characterization of the atomic flux was reported in a previous study \cite{letellier_loading_2023} and was not repeated here, as the estimated flux was sufficient for the purposes of the present work.

\begin{figure}[h]
	\centering
	\includegraphics[scale =0.6]{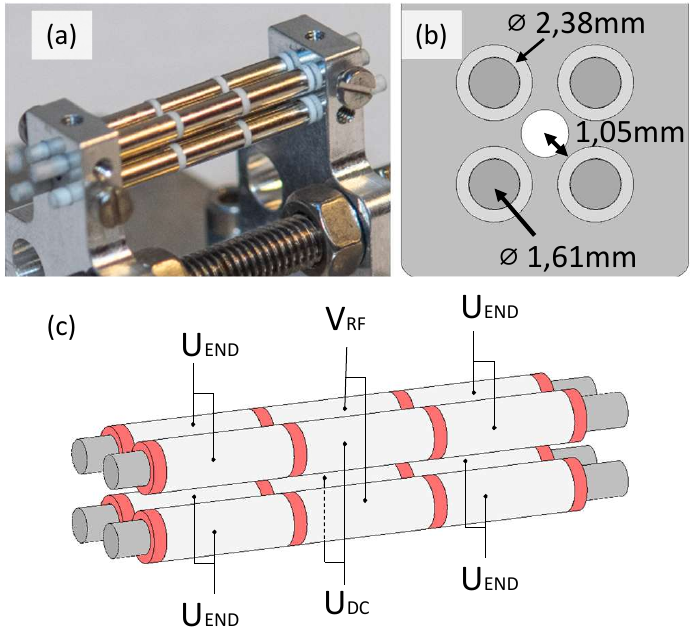}
	\caption{(a) Picture of the linear Paul trap. (b) Schematic side view of the trap with electrodes rods. (c) Schematic side view of the trap showing different electrodes.}
	\label{fig:trap}
\end{figure}

\subsection{Linear Paul trap} The ion trap is a linear Paul \cite{paul_electromagnetic_1990,raizen_ionic_1992}. The geometry consists of four parallel stainless steel tubes (2.38 mm outer diameter) mounted on Alumina ($\mathrm{Al}_2\mathrm{O}_3$) rods (1.61 mm diameter). These tubes are split in three sections separated by Alumina spacers (see Fig.~\ref{fig:trap}). The ion–electrode distance is $\mathrm{r_0}= $1.05 mm giving $\mathrm{r}/\mathrm{r}_0 = 1.13 $. This ratio ensures minimal fringe field effects and a closer to ideal quadrupolar potential \cite{gibson_numerical_2001,march_quadrople_nodate}.
The four central electrodes are arranged in two pairs on opposite diagonals: one pair is connected to the radio frequency (RF) voltage $\mathrm{V}_{\mathrm{RF}}$ and the other to the DC voltage $\mathrm{U}_\mathrm{DC}$. Electrodes at both ends of the trap provide axial confinement via a potential $\mathrm{U}_{\mathrm{END}}$ (see Fig.~\ref{fig:trap}c). A 1.5 mm hole is drilled in the electrode holders at the center of the trap’s transverse plane to allow optical and atom beam access (see Fig.~\ref{fig:trap}b).

\subsection{Radio frequency resonator}

\begin{figure}[h]
\centering
	\includegraphics[width=\columnwidth]{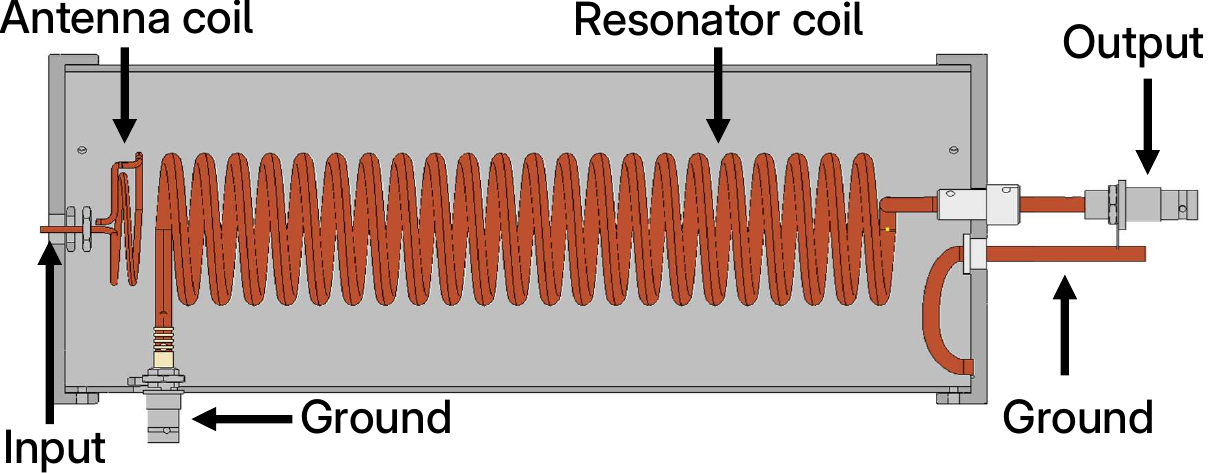}
   \caption{Mechanical scheme of the resonator showing the main coil and antenna coil. Input is driven by the amplified AWG signal, and output is connected to the trap electrodes.}

\label{fig:resonator}
\end{figure}

The radio-frequency (RF) drive for the ion trap is delivered through a shielded helical resonator, which provides both impedance matching to the trap electrodes and passive filtering of broadband noise from the drive electronics. The resonator was designed following the guidelines of Siverns~\textit{et al.}~\cite{siverns_application_2012} and consists of a single-layer copper coil with a diameter of 45~mm, height 230~mm, and 22 turns of 5~mm outer diameter copper tubing mounted coaxially within a cylindrical copper shield, as shown in Fig.~\ref{fig:resonator}(a). The drive signal is generated via an arbitrary waveform  (AWG) and amplified by a Mini-Circuits RF power amplifier, both with a 50 $\Omega$ output impedance.

The resonator was characterised in its operating configuration, with the trap connected, by measuring the transmission coefficient $S_{21}$ from 1 to 25~MHz with a miniVNA Tiny vector network analyser. The RF output of the analyser drives the resonator input, reproducing the 50~$\Omega$ source impedance of the amplifier, while the trap potential is measured by a Rigol RP1100D active high voltage differential probe. Since this probe is permanently installed to monitor the trap potential, its loading is part of the normal operating conditions. The resonant frequency, identified as the maximum of $|S_{21}|$, is $f_{0} = 11.5$~MHz. The loaded quality factor was extracted from the phase response of $S_{21}$ at resonance~\cite{kajfez1984q, sebastianprobst},

\begin{equation*}
    Q_{\mathrm{L}} \;=\; -\,\frac{f_{0}}{2}\,
    \left.\frac{\mathrm{d}\phi}{\mathrm{d}f}\right|_{f = f_{0}}
    \;=\; 156,
    \label{eq:QL}
\end{equation*}
where $\phi$ is the phase angle. As the measurement includes the 50~$\Omega$ source impedance, the trap and the monitoring probe, $Q_{\mathrm{L}}$ characterises the full loaded system: trap, probe, resonator and source impedance.

\subsection{Laser system} Strontium atoms are laser-ionized using a two-step photoionization scheme.
The first step excites the \(5s^2\,^1S_0  \rightarrow 5s5p\,^1P_1\) transition using a 461~nm Toptica DL PRO diode laser. The second step, to the auto-ionizing (AI) state \(4d^2+5p^2\,^1D_2\) \cite{baig_near-threshold_1998}, is driven with a 405~nm Thorlabs L405P20 bare diode laser with a FWHM of 1.3~GHz. This linewidth is sufficiently narrow compared to the AI state's full width at half maximum of approximately 260~GHz \cite{dai_multistep_1996}, ensuring efficient excitation despite the relatively broad transition.

\begin{figure}[h]
\centering
	\includegraphics[width=\columnwidth]{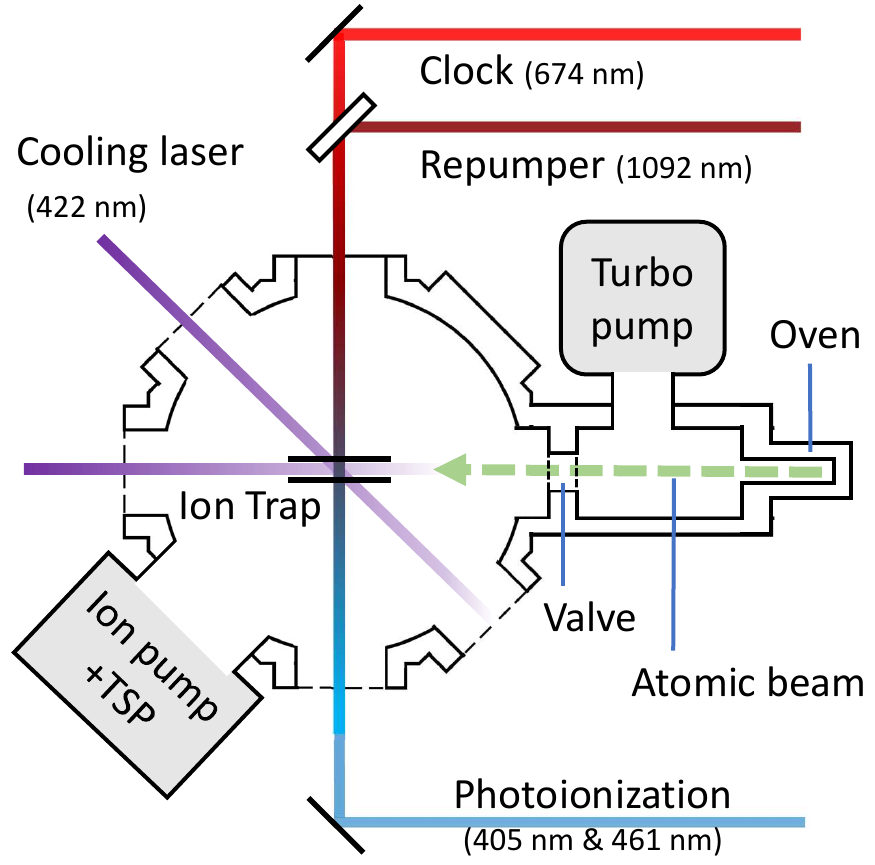}
   \caption{Top view of the ion trap showing the spatial arrangement of the laser beams, the atomic beam and the differential pumping. The science chamber is maintained at UHV using an ion getter pump and a titanium sublimation pump, while the oven section is independently pumped.}

\label{fig:trapchamber}
\end{figure}

The beams are fiber-coupled and delivered to the trapping region, where they overlap with the neutral atomic beam to produce \(\mathrm{Sr}^+\) ions inside the Paul trap (see Fig.\ref{fig:trapchamber}).

\begin{figure}[h]
	\centering
	\includegraphics[scale =0.6]{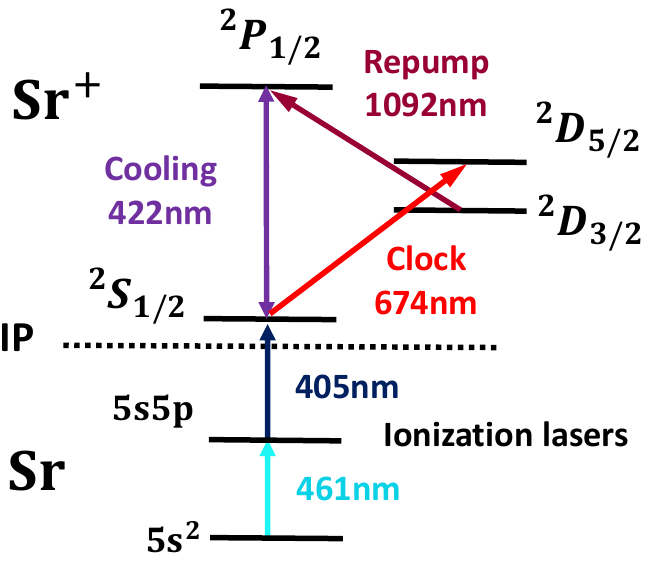}
   \caption{Energy level scheme of \({}^{88}\mathrm{Sr}^+\) and the laser-driven transitions used in the experiment.}
	\label{fig:level}
\end{figure}

Laser cooling is performed on the 422~nm \(5s\,^2S_{1/2} \rightarrow 5p\,^2P_{1/2}\) transition which can decay via a 5.5\% branching to the $4d\,^2D_{3/2}$ dark state. A  1092~nm repump laser is used to drive back the population into the $^2P_{1/2}$  to maintain cooling efficiency (see Fig. \ref{fig:level}).
Both wavelengths are provided by Toptica DL PRO diode lasers with sub MHz linewidths.

Typical laser powers delivered to the experimental region are approximately 10 $\mu\mathrm{W}$ at 461 nm, 40 $\mu\mathrm{W}$  at 422 nm, 1 mW at 405 nm and 500 $\mu\mathrm{W}$ at 1092 nm. The 422 nm cooling beam is focused onto the atoms using a final lens with a focal length of 15 cm, resulting in a beam waist of approximately 100 $\mu\mathrm{m}$ at the trapping region. Two separate 422 nm cooling-beam paths are implemented: one propagating transversely to the trap axis and the other intersecting it at an angle of 45°, providing cooling along two different directions.

A 674~nm Toptica DL 100 laser is used to drive the electric-quadrupole \(5s\,^2S_{1/2} \rightarrow 4d\,^2D_{5/2}\) transition. This laser serves as a probe for coherent excitation and high-resolution spectroscopy of the trapped \(\mathrm{Sr}^+\) ions.

All lasers are frequency-stabilized using a HighFinesse WS8 wavemeter, which is calibrated to the \({}^{85}\mathrm{Rb}\)\,\(5s\,^2S_{1/2}(F=2)\rightarrow6p\,^2P_{1/2}(F=3)\) transition via saturated absorption spectroscopy in a vapor cell. This calibration provides a frequency reference located approximately \(440~\mathrm{MHz}\) below the \(\mathrm{Sr}^{+}\)\,\(5s\,^2S_{1/2}\rightarrow5p\,^2P_{1/2}\) cooling transition\cite{shiner_absolute_2007}.

\subsection{Light collection}
\begin{figure}[h]
	\centering
	\includegraphics[width=\columnwidth]{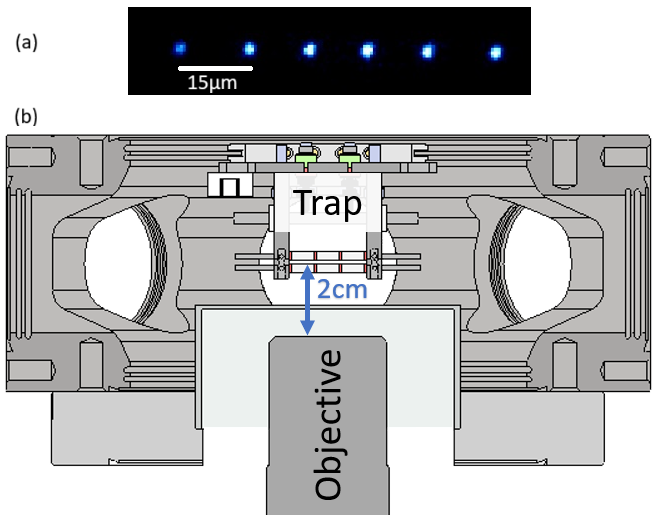}
\caption{(a) EMCCD snapshot of a six ions crystal in our trap. (b) Schematic of the 422\,nm fluorescence collection system. 
A 0.42\,NA objective, positioned 2\,cm from the ion trap thanks to a recessed vacuum viewport, 
collects the emitted photons and relays them to both the photomultiplier tube (PMT) and the imaging camera.}
	\label{fig:LCS2}
\end{figure}

Light emitted by the trapped ions is collected using a high numerical aperture (NA) light collection system (LCS) positioned 2 cm from the ions plane, enabled by a recessed viewport (see Fig. \ref{fig:LCS2}). This short working distance allows for a large collection solid angle, increasing photon detection efficiency. The collected light is focused by a 20x magnification objective (Mitutoyo M PLAN APO 20X) with a 0.42 NA, a resolution of 0.613 $\mathrm{\mu m}$  and a typical transmission of 75\% at 422 nm. Light is then directed to a 50/50 splitter cube  which sends the signal simultaneously to a CMOS Camera (HamamatsuORCA-Quest 2) for single-ion imaging with quantum efficiency of 82\% at 422nm and a photomultiplier tube (PMT) for photon counting. Background light is reduced by a bandpass filter (FWHM = 10 nm) centered on the fluorescence wavelength. Fine alignment stages allow precise positioning relative to the trap.

Far above saturation of the $5s\,^2S_{1/2} \rightarrow 5p\,^2P_{1/2}$  transition, each $\mathrm{Sr}^+$ ion scatters $422~\mathrm{nm}$ photons at a rate of 
$\Gamma/2 \approx 6.3\times10^{7}~\mathrm{s^{-1}}$ 
. For our objective, the collected solid angle represents about \(4.6\%\) of the total emission, yielding an ideal photon collection rate of approximately \(2.9~\mathrm{MHz}\) per ion at the entrance lens of the objective.

\section{First Demonstrations}

Here, we present the first performance tests carried out during the commissioning of the BICEPS trap. First, we explore the trapping conditions by mapping the stability diagram of the linear Paul trap and identifying operating regions. We then demonstrate isotope-selective loading of the trap and use it to showcase the spectroscopic capabilities of the apparatus through an initial measurement of the isotope shift for $^2D_{3/2} \rightarrow ^2P_{1/2}$ Repumping transition and $5s^2S_{1/2}\rightarrow 4d^2D_{5/2}$ Clock transition. 

\section{Stability diagram}
\label{sec:stability}
\begin{figure}[h!]
    \centering
    \includegraphics[width=\columnwidth]{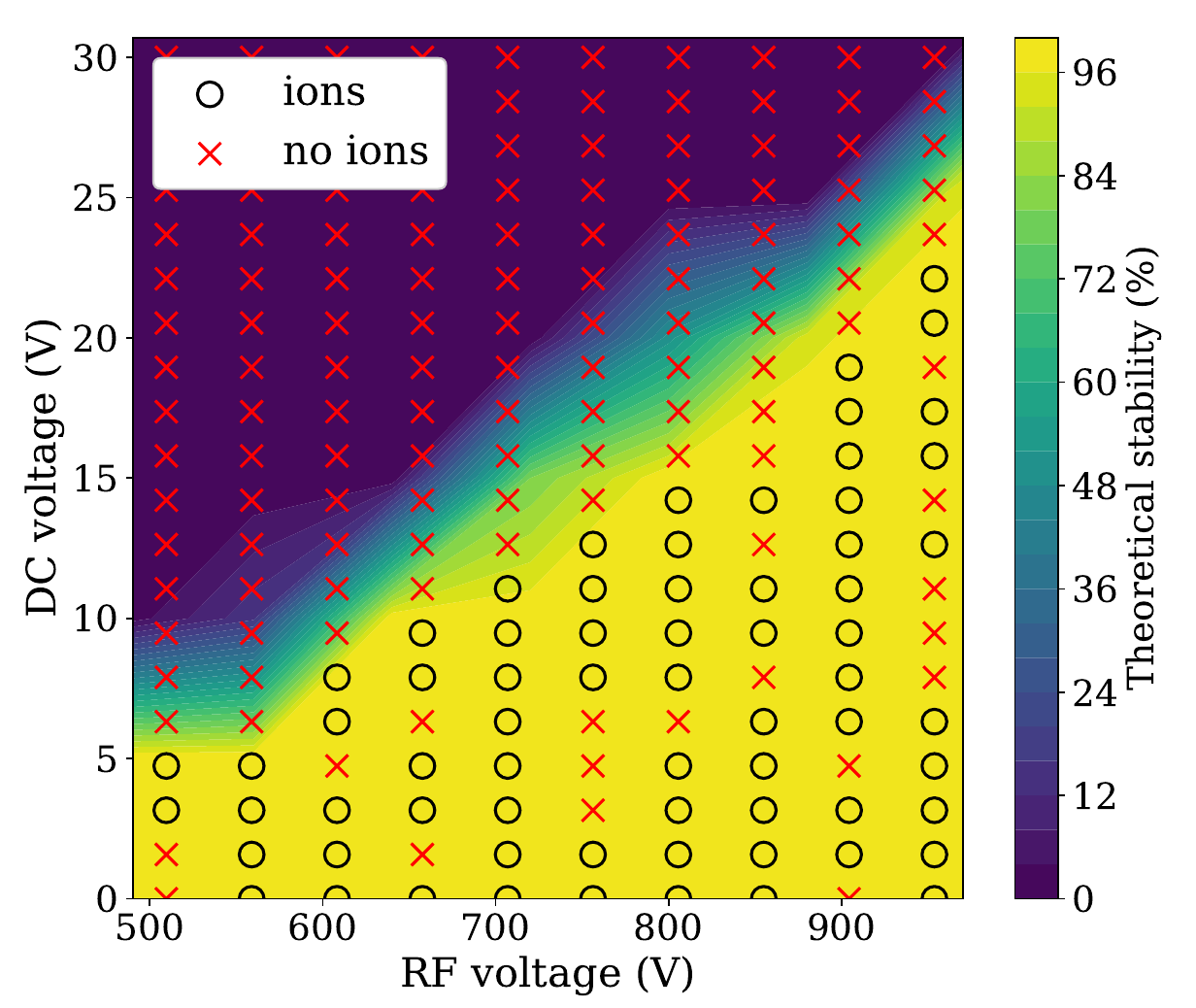}
    \caption{The color map shows the simulated ion stability. Experimental points are overlaid on the simulation. Ion presence was determined using time averaged fluorescence images. Black circles indicate trapped ions (signal above threshold), while red crosses indicate ion loss (below threshold).}
    \label{fig: stabdiagsim}
\end{figure}

To characterize the dynamical behavior of ions in our Paul trap, we compared experimentally determined stability regions with numerical simulations (see Fig. \ref{fig: stabdiagsim}). The dimensionless Mathieu parameters $a$ and $q$ were calculated from the applied DC and RF voltages according to
\begin{equation}
a = \frac{8 e V_{\mathrm{DC}}}{m r_0^2 \Omega^2},
\qquad
q = \frac{2 e V_{\mathrm{RF}}}{m r_0^2 \Omega^2},
\end{equation}
where $e$ is the elementary charge, $m$ the ion mass, $r_0$ the characteristic trap dimension, and $\Omega$ the RF drive angular frequency. The stability diagram was explored by systematically varying the RF and DC amplitudes, allowing reconstruction of the $(a,q)$ stability map of the system.

The experimental results, obtained by monitoring ion confinement and loss, show good qualitative agreement with the predicted stability boundaries from simulations. The presence of ions was determined by integrating the camera signal, providing a time-averaged fluorescence measure used to distinguish trapped from lost ions. The simulations were carried out using the ion-optics software SIMION by numerically integrating the full equations of motion in the time-dependent trapping potential, thereby accounting for micromotion effects beyond the pseudopotential approximation.
For every voltage configuration, 50 independent trajectories of single $^{88}Sr^+$ ions were simulated. The ions were initialized near the trap axis with positions drawn from uniform distributions corresponding to an axial spread of 0.02$\mu$m and a radial spread of 0.25$\mu$m. Their initial kinetic energies were uniformly distributed between 0 and 0.11eV, while their times of birth were randomly sampled between 0 and 0.1$\mu$s to probe different phases of the RF drive. Initial velocity directions were chosen from a uniform spherical distribution. Since only single-ion trajectories were considered, Coulomb interactions were neglected. Remaining discrepancies, corresponding primarily to experimentally unstable points within the theoretically stable region, are mainly attributed to imperfections in the electrode geometry, uncertainties in the applied voltages, and deviations from an ideal quadrupolar trapping field.

\section{Isotope-selective loading}

\begin{figure}[h]
    \centering
    \includegraphics[width=\columnwidth]{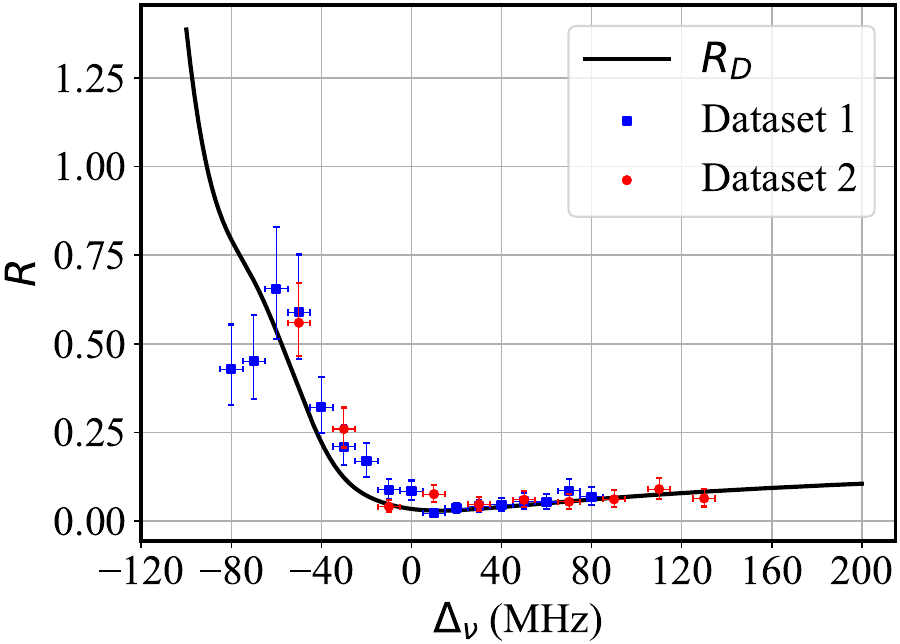}
    \caption{Calculated and measured dark-to-bright ion ratio (R) as a function of frequency detuning. The black curve ($R_D$) represents the theoretical model, while the red circles (Dataset 2) and blue squares (Dataset 1) show experimental measurements.}
    \label{fig: data}
\end{figure}

The isotope shift of the first transition of the ionization scheme makes isotope-selective excitation of the Sr atoms possible, and to perform isotope-selective loading of the ion trap. The relative efficiency of selectivity can be predicted using a simple theoretical model starting with the calculation of the \(5s^2\,^1S_0  \rightarrow 5s5p\,^1P_1\) transition spectrum, taking into account the abundances of the Sr isotopes, the isotope shifts \cite{Dubost2014}, relevant spectral line-broadening mechanisms such as the natural linewidth, power broadening, Doppler broadening, laser linewidth and the hyperfine structure of $^{87}$Sr. The relative frequency shifts due to the hyperfine structure are calculated using the Casimir formula \cite{bushaw_resonance_2000}:

\begin{equation}
    \Delta E_{F}= \frac{A}{2} \cdot C+\frac{B}{4} \cdot \frac{3 / 2 C(C+1)-2 I(I+1) J(J+1)}{(2 I-1)(2 J-1) IJ},
    \label{eq: frequency shift HFS}
\end{equation}

with $C=\mathrm{F}(\mathrm{~F}+1)-I(I+1)-J(J+1)$, where $J$ is the total angular momentum of the electron, $I$ is the nuclear spin and $F = J + I$  is the total angular momentum of the atom. $A$ and $B$ are the magnetic dipole and electric quadrupole hyperfine coupling constants, respectively. The relative intensities of the hyperfine structure components are calculated using the following formula

\begin{equation}
    I_{r}=(2 F+1)\left(2 F^{\prime}+1\right)\left\{\begin{array}{ccc}
    J & I & F \\
    F^{\prime} & 1 & J^{\prime}
    \end{array}\right\}^{2},
    \label{eq: scaled amplitude}
\end{equation}

where the primes on the quantum numbers stand for the final state and the quantum numbers without a prime for the initial state \cite{Raven2025}. The calculated spectrum is shown in Fig. \ref{fig: spectrum} together with the separate contributions of the different stable Sr isotopes as a function of the frequency of the laser with respect to the resonance frequency of the \(5s^2\,^1S_0  \rightarrow 5s5p\,^1P_1\) transition in \(^{88}\mathrm{Sr}\). These separate contributions can be used to calculate the ratio between the summed contribution of all isotopes except the isotope of interest and the contribution of the isotope of interest itself. For $^{88}$Sr:

\begin{figure}[h!]
    \centering
    \includegraphics[width=\columnwidth]{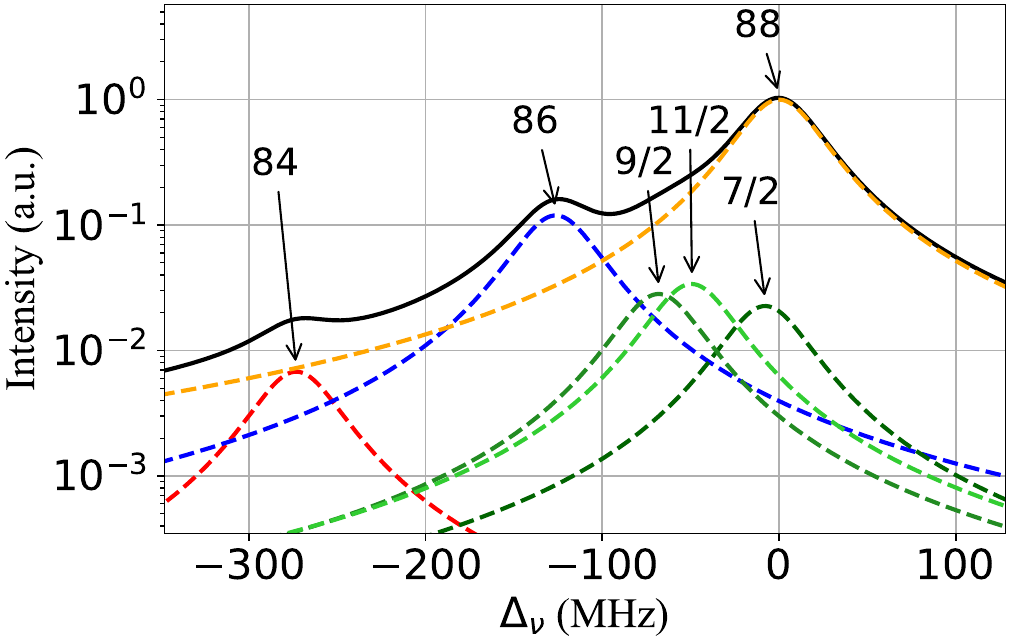}
    \caption{The calculated Sr isotope spectrum regarding the \(5s^2\,^1S_0  \rightarrow 5s5p\,^1P_1\) transition (black curve). The dashed curves show the spectral lines of the different isotopes normalized to $^{88}$Sr. The numbers above the peaks indicate the isotope in case of the integers and the hyperfine structure level of $^{87}$Sr in case of the half integers.}
    \label{fig: spectrum}
\end{figure}

\begin{equation}
    R = \frac{C(^{84}Sr) +\ C(^{86}Sr) +\ C(^{87}Sr)}{C(^{88}Sr)},
\end{equation}

 where $C(^{A}Sr)$ is the contribution of that isotope to the spectrum. This ratio is shown in Fig. \ref{fig: data} as the black curve, again as a function of the frequency detuning. The minimum of this ratio corresponds to the optimal detuning frequency to maximize the selective loading of $^{88}$Sr in the ion trap. Using the theoretical model, a minimum is found at a positive detuning of 12.2 MHz, with a corresponding fraction of 97.2\% for selectively loading $^{88}$Sr. Two experimental datasets are also shown in Fig. \ref{fig: data} and compared with the model. Since only the $^{88}$Sr$^{+}$ ions are selectively excited by the 422 nm cooling and detection laser due to the isotope shifts and hyperfine structure of $^{87}$Sr, $R$ is experimentally determined by counting the number of dark ions in the crystal relative to the bright $^{88}$Sr$^{+}$ ions. The measurements show good agreement with the calculations for the majority of the experimental data, demonstrating that the theoretical model can be used to perform isotope-selective loading in the ion trap. Only the first two data points of Dataset 1 lie below the theoretical model. This deviation may be attributed to the fact that crystals can only be effectively cooled when a sufficient number of $^{88}$Sr$^{+}$ ions are present in the crystal, potentially introducing a selection bias in the measurement process. The model can also be easily adapted for the other isotopes. However, this method is not super effective with a maximum selectivity of only 97.2\%. This selectivity is mainly limited by the small isotope shifts of the \(5s^2\,^1S_0  \rightarrow 5s5p\,^1P_1\) transition of Sr, causing the spectral lines of the different isotopes to overlap more. Other methods employing double- and triple-resonance ionization schemes achieve higher isotopic selectivity, aiming to improve the efficiency of trace-level detection of the radioisotope $^{90}$Sr \cite{bushaw_resonance_2000,jung_laser_2017,cheon_investigation_2018,iwata_isotope_2021}.

\section{Isotope shift}
\label{sec:isotopeshift}

\begin{figure}
    \centering
    \includegraphics[width=0.99\linewidth]{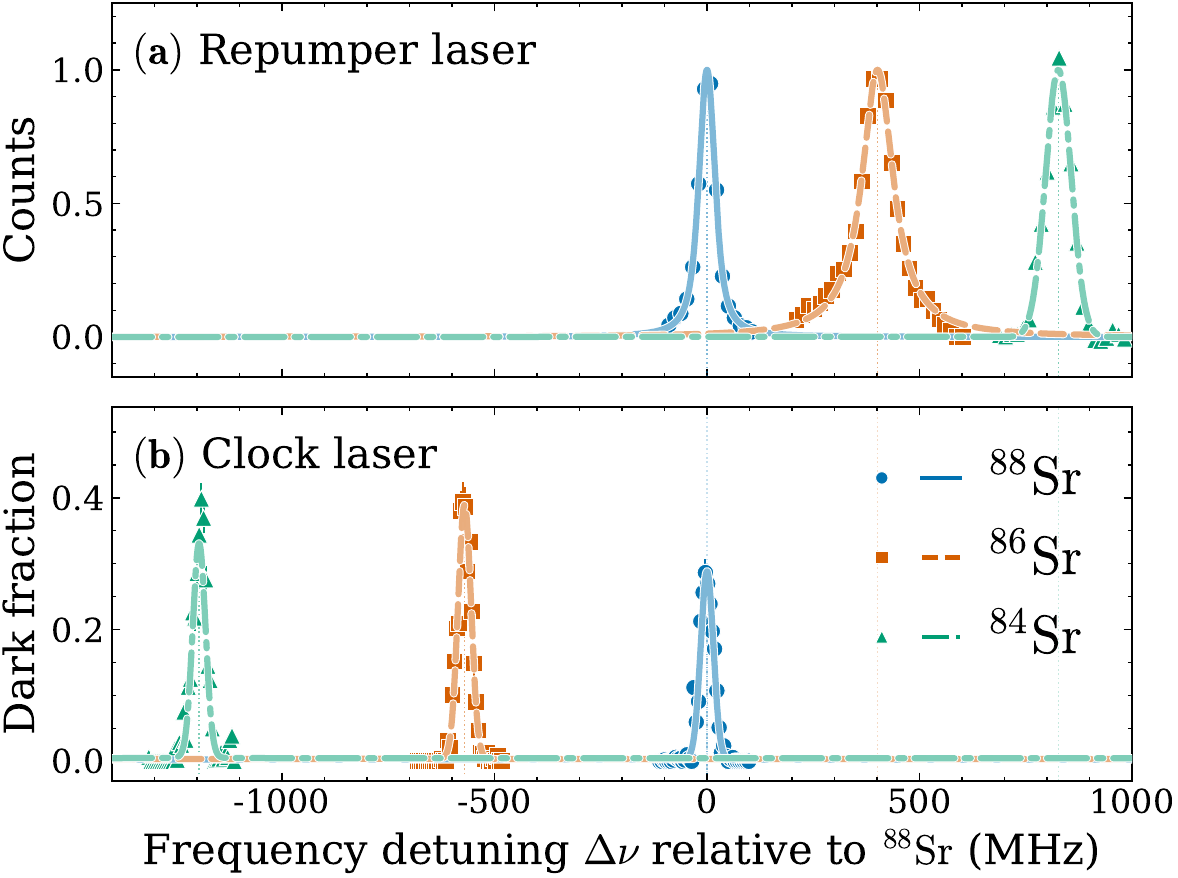}
    \caption{Recorded spectra for $^{88}$Sr$^+$, $^{86}$Sr$^+$, and $^{84}$Sr$^+$ isotopes (datapoints) and Voigt fit (dashed colored lines). \textbf{(a)} $\lambda \approx 1092$~nm $^2D_{3/2} \rightarrow ^2P_{1/2}$ repumping transition \textbf{(b)} $\lambda \approx 674$~nm $^2S_{1/2}\rightarrow ^2D_{5/2}$ clock transition.}
    \label{fig:isotop_shift}
\end{figure}

\begin{figure}
    \centering
    \includegraphics[width=0.99\linewidth]{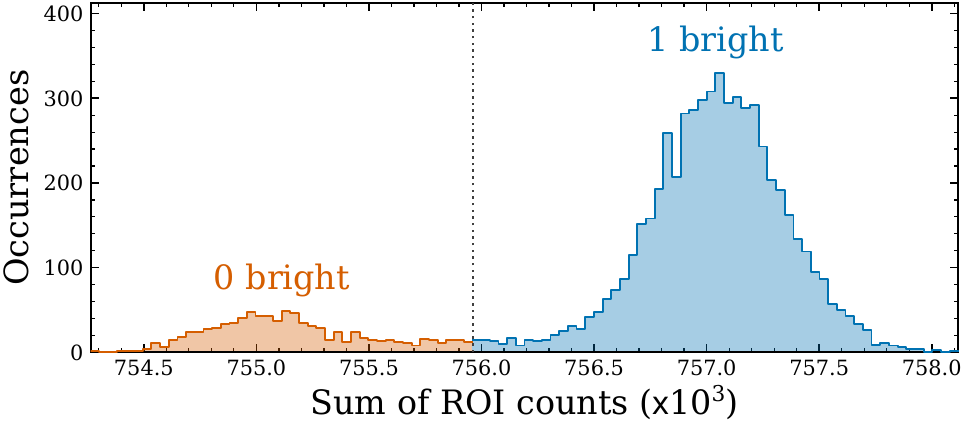}
    \caption{Distribution of sum of scattered photons recorded on the camera over all measurements for a scan of  the $674$~nm clock laser frequency.
    The two peaks correspond to the ion being bright (1 bright) or shelved in the $4d\,^2D_{5/2}$ state (0 bright). The dotted line indicates the threshold used to classify if the ion was dark or bright. The non-zero dark level is due to background light.}
    \label{fig:histogram}
\end{figure}

\begin{table}[t]
  \centering

  \begin{tabular*}{\columnwidth}{@{\extracolsep{\fill}} l l r r l}
    \hline
    Transition & Isotope & $\delta\nu$ (MHz) & Literature (MHz) & Ref. \\
    \hline
    \multirow{2}{*}{Repump.} & $^{86}$Sr$^+$ & $+399.9(2.8) [\pm 5]$ & $+402 \pm2$  & \cite{Dubost2014} \\
                             & $^{84}$Sr$^+$ & $+827.1(2.8) [\pm 5]$ & $+828 \pm4$  & \cite{Dubost2014} \\
    \hline
    \multirow{2}{*}{Clock}   & $^{86}$Sr$^+$ & $-570.2(4.5) [\pm 5]$ & $-569.9 \pm 4.3$  & \cite{Trichev2025} \\
                             & $^{84}$Sr$^+$ & $-1192.9(4.5) [\pm 5]$ & $-1186.7 \pm 7.2$ & \cite{Trichev2025} \\
    \hline
  \end{tabular*}
  
  \caption{Measured isotope shifts $\delta\nu = \nu_A - \nu(^{88}\mathrm{Sr}^+)$ for the three singly ionized strontium ($\mathrm{Sr}^+$) transitions. Uncertainties are $1\sigma$ standard error of the mean $\sigma_{^{A}\mathrm{Sr}^+} \sigma_{^{88}\mathrm{Sr}^+}$. Statistical uncertainty for the low-abundance $^{84}$Sr$^+$ was determined via error propagation from the more abundant $^{86}$Sr$^+$ dataset. ( ) statistical; [ ] systematic uncertainties (dominated by wavemeter drift).}
    \label{tab:shifts}
\end{table}

\begin{table}[t]
  \centering
  \begin{tabular*}{\columnwidth}{@{\extracolsep{\fill}} l l l l}
    \hline
     & Transition & Laser & Power \\
    \hline
    Cooling   & $5s^2S_{1/2}\rightarrow 5p^2P_{1/2}$ & 422~nm  & 40~$\mu$W \\
    Repumping & $4d^2D_{3/2}\rightarrow 5p^2P_{1/2}$ & 1092~nm & 500~$\mu$W \\
    Clock     & $5s^2S_{1/2}\rightarrow 4d^2D_{5/2}$ & 674~nm  & 200~$\mu$W \\
    \hline
  \end{tabular*}
    \caption{Typical laser powers delivered to the trap.}
    \label{tab:laser_powers}
\end{table}

To extract isotope shifts, we perform spectroscopic measurements on individual strontium isotopes confined in a small Coulomb crystal. The spectra are obtained by scanning the probe laser across the relevant transitions for isotopes $^{84}$Sr$^{+}$, $^{86}$Sr$^{+}$ and $^{88}$Sr$^{+}$ while recording the resulting 422\,nm fluorescence response of the ion ensemble on the camera. The signal was integrated over a region of interest (ROI). The ROI is defined as covering the entire Coulomb crystal.
Typical laser powers used are reported in table~\ref{tab:laser_powers}.

For the $1092$~nm ($^2D_{3/2} \rightarrow ^2P_{1/2}$) transition (Fig.~\ref{fig:isotop_shift}(a)), the recorded fluorescence datapoints were binned (2 MHz bins) and the resulting line fitted with a Voigt profile to extract the resonance centre. When the repumper was detuned far from resonance, Doppler cooling lost efficiency due to ions being shelved in the $^2D_{3/2}$ level, and melting of the Coulomb crystal was observed. This heating may have distorted the line shape at off resonance frequencies, but it does not affect the center part of the profile that determines the fit.

The $674$~nm ($5s\,^2S_{1/2} \rightarrow 4d\,^2D_{5/2}$) clock transition (Fig.~\ref{fig:isotop_shift}(b)) is an electric-quadrupole transition with a low transition probability ($A \approx 2.56$~s$^{-1}$) \cite{letchumanan_lifetime_2005}.
An ion excited by the $674$~nm laser is shelved in the long-lived $4d\,^2D_{5/2}$ state, where it stops scattering $422$~nm photons and appears dark.
Each ion is therefore either fully bright or fully dark, and only few ions are shelved during each measurement.
As a result, the $422$~nm fluorescence signal changes in discrete steps instead of varying smoothly with laser frequency.
Each ion is then classified as bright or dark.
For a given 674 nm laser frequency, the number of bright ions is determined from the histogram of the sum of photons recorded by the camera in the ROI for all measurements at this frequency.
To determine a threshold we  observe the histogram of  all measurements across all frequencies (Fig.~\ref{fig:histogram}). We observe on the histogram peaks that corresponds to dark and bright states of the ion.  Setting a threshold at the equidistant point between these peaks determines the number of shelved ions per frequency step ($2$~MHz intervals) enabling determination of the bright-to-dark ratio in Fig.~\ref{fig:isotop_shift}(b).

Excess micromotion was not compensated ($\Omega_{\rm rf}/2\pi = 11.5$~MHz)  \cite{dube2014high}.
The ion crystal temperature of $T \approx 10$~mK, is likely set by the uncompensated micromotions, and is consistent with the observed crystal ion spacing $\approx 15~\mu$m \cite{Thompson_2015}. Resulting Doppler width is about $3.4$~MHz and the wavemeter-lock jitter was extracted from the data and is $1.1$~MHz rms for both cooling and clock laser and $0.14$~MHz rms for repump.
At $1092$~nm the natural width ($\Gamma/2\pi = 21.5$~MHz) already exceeds $\Omega_{\rm rf}/2\pi$, and the line is dominated by power broadening.
The observed linewidth of $67 \pm 22$~MHz (Fig.~\ref{fig:isotop_shift}(a)) correspond, in a two-level model, to a saturation parameter in the order of $s =10$. The broader linewidth of the $^{86}$Sr$^+$ repump results from using higher repump laser power in this scan. The beam diameter at the position of the ions was not characterised, and the beam waist may lie slightly away from the ion crystal.
The $674$~nm line calls for a different explanation. The $S_{1/2} \rightarrow D_{5/2}$ quadrupole transition has a sub-hertz natural linewidth, so power broadening itself is not expected to produce a width on the MHz scale. Yet the measured FWHM is $34.26 \pm 1.51$~MHz (Fig.~\ref{fig:isotop_shift}(b)), far above the Doppler width and the wavemeter-lock jitter.
Because the cooling and repump lasers stay on during interrogation, the observed width is likely dominated by the $422$~nm light, which couples the $S_{1/2}$ ground state to the short-lived $P_{1/2}$ level and broadens it on the scale of its linewidth.
In addition, the uncompensated excess micromotion produces sidebands at $\pm 11.5$~MHz from the carrier. Since the carrier width is comparable to this spacing, the sidebands are not resolved and merge with the carrier into a single envelope.

The lower peak dark fraction of the $^{88}$Sr$^+$ scan reflects a lower $674$~nm excitation probability in that run, not an isotope effect. It changes only the line height, not the centres or widths used to extract the isotope shifts.

The dominant systematic arises from the wavemeter used to read the laser frequencies, which was only calibrated once and not locked to an absolute optical reference: its drift over the hour-long scans is the leading source of error on the extracted shifts.
The resulting isotope shifts, summarised in table~\ref{tab:shifts}, agree with literature values within $1\sigma$. In this table, round brackets are statistical uncertainties, and square brackets are the systematic uncertainty.

\section{Prospects \& conclusions}

These measurements demonstrate the capability of the BICEPS trap to perform spectroscopy on multiple strontium isotopes under stable trapping conditions. The extracted isotope shifts for both the repumping and clock transitions are in good agreement with previously reported literature values within experimental uncertainties, validating the measurement and analysis procedures. More generally, this first demonstration confirms that trapped-ion spectroscopy in the BICEPS setup provides a robust and flexible platform for precision studies of isotope-dependent energy level structure, making progress toward future measurements on short-lived radionuclides at  radioactive-beam facilities. In the next stage, BICEPS will be coupled to the STRIPE trap \cite{10.1063/5.0287178}, enabling a two-step preparation scheme in which ions are first decelerated, cooled, and bunched before injection into BICEPS for precision interrogation. Ongoing developments include refinement of the RF and DC potentials to improve confinement stability and reduce micromotion  as well as RF electrodes to drive transitions between hyperfine sublevels of the same level, and the implementation of frequency-stable laser systems suited for probing narrow electronic or hyperfine transitions. With these upgrades, BICEPS will be able to accommodate a broad range of radionuclides, including species that cannot be directly laser cooled, for which sympathetic cooling schemes could be foreseen. The combined STRIPE–BICEPS platform will thus make high-precision spectroscopy accessible for short-lived isotopes, opening opportunities to extract electromagnetic moments, isotope shifts, and other structure-dependent observables across extended isotopic chains.

\section{Authors Declarations}
\subsection{Conflict of Interest}

The authors have no conflicts to disclose.

\subsection{Authors contribution}

\textbf{P. Lassègues} : Conceptualization (lead); Formal analysis (lead); Investigation
(equal); Methodology (equal); Writing – review \& editing (lead)\\
\textbf{J.A.L. Grondin} : Formal analysis (equal); Investigation (equal); Methodology (equal); Writing – review \& editing (equal)\\
\textbf{N. Vlekken} : Formal analysis (equal); Investigation
(equal); Methodology (equal); Writing – review \& editing (equal)\\
\textbf{R. Van Duyse} : Formal analysis (supporting); Methodology (equal); Investigation (equal); Writing – review \& editing (supporting) \\
\textbf{B. Hendrickx} : Formal analysis (equal); Writing – review \& editing (supporting)\\
\textbf{A. Dorne} : Conceptualization (supporting); Investigation (supporting); Writing – review \& editing (supporting)\\
\textbf{S. Kraemer} : Investigation (equal); Writing – review \& editing (supporting)\\
\textbf{R.P. de Groote} : Conceptualization (equal); Funding acquisition
(lead); Methodology (equal); Project administration (lead); Supervision (lead); Writing – review \& editing (equal)

\subsection{Data availability statement}
The data that support the findings of this study are available from the corresponding author upon reasonable request.

\begin{acknowledgments}

\end{acknowledgments}

\clearpage
\bibliography{references_clean}

\end{document}